\documentclass[paper]{IEEEtran}
\usepackage{bm}
\usepackage{caption}
\usepackage{yfonts}
\usepackage{relsize}
\usepackage{xcolor}
\usepackage{combelow}
\usepackage{comment}
\usepackage{amsmath,amssymb,amsfonts}
\usepackage{algorithmic}
\usepackage{textcomp}
\def\BibTeX{{\rm B\kern-.05em{\sc i\kern-.025em b}\kern-.08em
    T\kern-.1667em\lower.7ex\hbox{E}\kern-.125emX}}
\usepackage{tikz,graphicx}
\usepackage{color}
\usepackage[mathscr]{eucal}
\usepackage{esint}

\def\XXint#1#2#3{{\setbox0=\hbox{$#1{#2#3}{\int}$}
     \vcenter{\hbox{$#2#3$}}\kern-.5\wd0}}

\newcommand{\be}[1]{\begin{equation} \label{#1} }
\newcommand{\bea}[1]{\begin{eqnarray} \label{#1} }

\newcommand{\bfi}{\begin{figure}}
\newcommand{\efi}{\end{figure}} 
\newcommand{\ee}{\end{equation}}
\newcommand{\eea}{\end{eqnarray}}
\newcommand{\bib}{\bibitem}
\newcommand{\lbl}{\label}

\newcommand{\w}{{\omega}}

\newcommand{\vK}{{\bf K}}

\newcommand{\ve}{{\bf e}}

\newcommand{\vh}{{\bf h}}

\newcommand{\vu}{{\bf u}}

\newcommand{\vzh}{{\bf \hat{z}}}
\newcommand{\vyh}{{\bf \hat{y}}}
\newcommand{\vxh}{{\bf \hat{x}}}

\newcommand{\vr}{{\bf r}}
\newcommand{\vH}{{\bf H}}
\newcommand{\vE}{{\bf E}}
\newcommand{\vM}{{\bf M}}
\newcommand{\vP}{{\bf P}}

\newcommand{\vB}{{\bf B}}

\newcommand{\vD}{{\bf D}}
\newcommand{\vJ}{{\bf J}}

\newcommand{\vT}{{\bf T}}

\newcommand{\vQ}{{\bf Q}}

\newcommand{\dJ}{\overline{\bf J}}

\newcommand{\dT}{\overline{\bf T}}
\newcommand{\dI}{\overline{\bf I}}

\newcommand{\dmu}{\overline{\mbox{\boldmath $\mu$}}}
\newcommand{\dep}{\overline{\mbox{\boldmath $\epsilon$}}}
\newcommand{\dnu}{\overline{\mbox{\boldmath $\nu$}}}
\newcommand{\dtau}{\overline{\mbox{\boldmath $\tau$}}}
\newcommand{\dsig}{\overline{\mbox{\boldmath $\sigma$}}}
\newcommand{\dchi}{\overline{\mbox{\boldmath \raisebox{.2ex}{$\chi$}}}}

\newcommand{\vcJ}{\mbox{\boldmath ${\mathcal J}$}}

\newcommand{\vcM}{\mbox{\boldmath ${\mathcal M}$}}
\newcommand{\vcE}{\mbox{\boldmath ${\mathcal E}$}}
\newcommand{\vcH}{\mbox{\boldmath ${\mathcal H}$}}

\newcommand{\vcB}{\mbox{\boldmath ${\mathcal B}$}}

\newcommand{\V}{{\mathcal V}}
\newcommand{\vnh}{{\bf \hat{n}}}

\newcommand{\eps}{\epsilon}

\newcommand{\vtJ}{{\textfrak{J}}}
\newcommand{\vtM}{{\textfrak{M}}}

\newcommand{\tsJ}{{\textswab{J}}}
\newcommand{\tsM}{{\textswab{M}}}
\newcommand{\mft}{{\mathfrak{t}}}
\title{General Electromagnetic Reciprocity Theorems in the Frequency and Time Domains}
\begin{document}
\title{General Electromagnetic Reciprocity Theorems in the Frequency and Time Domains}
\author{Arthur D. Yaghjian\IEEEauthorrefmark{1}, \IEEEmembership{Life Fellow, IEEE}\vspace{-4mm}
\thanks{\IEEEauthorrefmark{1}A.D. Yaghjian works as an independent Electromagnetics Research Consultant, Concord, MA 01742 USA (e-mail: a.yaghjian@comcast.net).}
}
\maketitle
\thispagestyle{empty}
\begin{abstract}
General Lorentz, Fel'd--Tai, and Rumsey electromagnetic reciprocity theorems,  as well as the corresponding  ``conjugate'' reciprocity theorems, are derived for both radiation and scattering problems.   In addition, useful Lorentz-like and Fel'd--Tai-like  equivalent-current bilinear theorems are derived that do not require reciprocity relations and thus apply to time-varying media.    All the frequency-domain reciprocity and  equivalent-current bilinear theorems are Fourier transformed to obtain convolution or correlation (for the conjugate theorems) time-domain reciprocity and  equivalent-current bilinear theorems.  The primary references for each of the reciprocity theorems are given when available while noting which of the derived reciprocity theorems and relations between constitutive parameters are evidently new.  The frequency-domain reciprocity theorems are applied to multiport waveguide junctions, resonant cavities, and transformer circuits to illustrate how the conventional and conjugate reciprocity theorems can each provide their own unique useful information.  The Lorentz-like equivalent-current bilinear theorem is combined with the Lorentz reciprocity theorem to determine a general formula for the output of a receiving antenna (or the electric field of a scatterer) in terms of the incident electric field over its impressed plus induced sources when the antenna is transmitting (or over the electric-dipole-induced sources in the scatterer).
\end{abstract}
%
%
%
%
\section{Introduction \lbl{Intro}}
\IEEEPARstart{G}{eneral} (for bianisotropic media with electric and magnetic  impressed currents) reciprocity theorems (as opposed to particular examples of reciprocity) apparently began in acoustics with Helmholtz's 1860 paper \cite{Helmholtz1860} and Rayleigh's 1877 book on the ``Theory of Sound'' in which he mentions without proof that similar reciprocity theorems hold for voltages and currents in electromagnetic circuits  \cite[sec. 78]{Rayleigh}.  The classic electromagnetic reciprocity theorem was derived by Lorentz in an 1896 paper \cite{Lorentz1896}.  Since that time, several reciprocity theorems have been derived for electromagnetic radiators and scatterers in both the frequency and time domains.  These reciprocity theorems appeared in various publications widely separated in time during the twentieth century.  However, a literature search indicates that no review article or textbook exists where these different electromagnetic reciprocity theorems have all been systematically and straightforwardly derived.  Consequently, the objective of the present paper is to remedy this deficiency.  In obtaining the known reciprocity theorems methodically from the fundamental Maxwell equations, several of these theorems are automatically generalized to bianisotropic media with electric and magnetic impressed currents.  In addition, several new reciprocity theorems are revealed.  The analysis begins by deriving general conventional and conjugate Lorentz, Fel'd--Tai, and Rumsey reciprocity theorems and relations in the frequency domain.   Then, with the help of Fourier convolution and correlation theorems, the corresponding reciprocity theorems in the time domain are obtained.
\par
In addition to the general reciprocity theorems,  Lorentz-like and Fel'd--Tai-like equivalent-current bilinear  theorems are derived without the requirement of reciprocity relations.  The frequency-domain reciprocity and equivalent-current bilinear theorems are applied to obtain useful reciprocity conditions and formulas for multiport waveguide junctions, resonant cavities, transformer circuits, and receiving antennas (or illuminated scatterers).
\par
The frequency-domain reciprocity theorems are proven for linear locally bianisotropic material with electric and magnetic impressed currents, and thus, in the time domain, linear and time-invariant media are assumed for the reciprocity theorems.\footnote{A medium/material (the two terms are used interchangeably throughout) is defined as ``reciprocal'' if the relevant reciprocity theorem applies to that medium/material; see (\ref{3}) and (\ref{3'}), for example.  A medium/material is defined in the time domain as ``time-invariant'' if for any time shift, the time-shifted inputs (which can be the impressed sources or primary fields) produce the same time-shifted outputs (which can be the induced sources or secondary fields).} The equivalent-current bilinear theorems require only Maxwell's dipolar equations with equivalent currents, which can be nonlinearly related to the fields and arbitrarily time varying (not necessarily time-invariant) in the time domain; thus they apply to time-varying media.  Both the bianisotropic material and equivalent currents can be lossy or gainy and inhomogeneous.
\par
All the bilinear reciprocity and equivalent-current theorems herein involve only scalar integrals.  Lindell and Sihvola have derived a bilinear vector reciprocity theorem involving the Lorentz forces on electric and magnetic charge-currents \cite{L&S}.  Liu et al. derived the Fel'd--Tai analogue to the bilinear vector Lorentz-force reciprocity theorem \cite{Liu}.\\[-5mm]
\section{Frequency-Domain Reciprocity and Equivalent-Current Bilinear Theorems\lbl{FDR}\\[-.5mm]}
In this section, general reciprocity theorems in the frequency domain are derived using the vector analogue of Green's second identity \cite[sec. 4.14]{Stratton} as exemplified in the paper by Tai \cite{Tai1992}.  This identity can be expressed as
\bea{1}
\int\limits_V[ \vQ(\vr)\cdot\nabla\times\nabla\times\vT(\vr) - \vT(\vr)\cdot\nabla\times\nabla\times\vQ(\vr)] dV\nonumber\\[-3mm] = \int\limits_S [\vT(\vr)\times\nabla\times\vQ(\vr) -\vQ(\vr)\times\nabla\times\vT(\vr)]\cdot \vnh\, dS
\eea
where $\vT(\vr)$ and $\vQ(\vr)$ are vector functions of the space position vector $\vr$, $V$ is a volume (three-dimensional region of space) with surface $S$, and $\vnh$ is the unit normal (pointing out of $V$) to the surface $S$.   It is assumed throughout that the vectors $\vQ(\vr)$ and $\vT(\vr)$, as well as $V$ and $S$, are mathematically well behaved enough that the volume and surface integrals in (\ref{1}) exist.  The volume-$V$/surface-$S$ can be simply or multiply connected.  All the frequency-domain reciprocity and equivalent-current bilinear theorems will be derived by choosing $\vQ(\vr)$ and $\vT(\vr)$ as different field vectors in Maxwell's equations for dipolar media with $e^{-i\w t}$ (angular frequency $\w \ge0$) time dependence.  These dipolar Maxwell equations can be written as \cite[sec. 1.6]{Stratton}
\begin{subequations}
\lbl{2}
\be{2a}
\nabla\times\vE =  i\w\mu_0 \vH +i\w\mu_0\vM
\ee
\be{2b}
\nabla\times\vH  =  -i\w\eps_0\vE  -i\w\vP +\vJ
\ee
\end{subequations}
with $(\mu_0,\eps_0)$ the permeability and permittivity of free space and where $-i\w \mu_0\vM$ can be considered as a magnetic current.   The spatial dependence $\vr$ of the electric and magnetic field vectors $\vE(\vr)$ and $\vH(\vr)$, the volume electric and magnetic polarization vectors $\vP(\vr)$ and $\vM(\vr)$, and the volume electric ``conduction'' current vector $\vJ(\vr)$ is omitted in (\ref{2}).   The $\vJ$, $\vP$, and $\vM$ can contain impressed and induced parts. 
The frequency dependence of all these field and source vectors is understood but not shown throughout.
\par
The constitutive relations
\begin{subequations}
\lbl{2'}
\be{2'a}
\vD = \eps_0\vE +\vP
\ee
\be{2'b}
\vB = \mu_0(\vH + \vM)
\ee
\end{subequations}
combine with the divergences of (\ref{2}) to yield
\begin{subequations}
\lbl{2''}
\be{2''a}
\nabla\cdot\vD = \nabla\cdot\vJ/(i\w) =  \rho
\ee
\be{2''b}
\nabla\cdot\vB = 0
\ee
\end{subequations}
where $\rho(\vr)$ is the volume charge density, and the electric charge-current continuity equation has been included in the second equation of (\ref{2''a}).
\par
By taking the curls of the Maxwell equations in (\ref{2a}) and (\ref{2b}) and substituting from (\ref{2b}) and (\ref{2a}), respectively, then using (\ref{2'}), one obtains the following double curl equations for $\vE$ and $\vH$
\begin{subequations}
\lbl{2vw}
\be{2vwa}
\nabla\times\nabla\times\vE  = \w^2\mu_0[\vD -  \vJ/(i\w)]  +i\w\mu_0\nabla\times\vM
\ee
\be{2vwb}
\nabla\times\nabla\times\vH =  \w^2\eps_0\vB  + \nabla\times(\vJ -i\w\vP)
\ee
\end{subequations}
where, of course, $\vD$ and $\vB$ can be substituted from (\ref{2'}) into the right-hand sides of (\ref{2vwa}) and (\ref{2vwb}).
\par
To obtain bilinear reciprocity theorems, assume that the volume $V$ in (\ref{1}) can contain dipolar material with electric conduction current and polarizations linearly related to $\vE$ and $\vH$.   The most general dipolar linear local (spatially nondispersive)\footnote{Since Maxwell's equations show that $\vE$ is linearly related to $\nabla\times\vH$, and $\vH$ to $\nabla\times\vE$, some authors prefer to consider bianisotropy as weakly spatially dispersive \cite{Caloz2}.  Taking the Fourier transform (\ref{FTt}) and using the convolution theorem (\ref{FC}) to convert the frequency-domain equations in (\ref{Bian}) to the time-domain equations shows that these linear bianisotropic constitutive relations imply a linear time-invariant (LTI) medium.  When the term ``bianisotropic'' is used alone (unmodified) herein, it means that the media under consideration satisfies (\ref{Bian}).}  constitutive relations are the linear bianisotropic constitutive relations, which can be expressed as (combining $\vJ/(i\w)$ with $\vD$)
\begin{subequations}
\label{Bian}
\be{Biana}
\vD - \vJ/(i\w)=\dep \cdot \vE + \dtau \cdot \vH - \vtJ/(i\w)
\ee
\be{Bianb}
\vB = \dmu \cdot \vH + \dnu \cdot \vE - \vtM/(i\w)
\ee
where $\dep,  \dmu$, and $(\dtau, \dnu)$  are electric, magnetic, and magnetoelectric bianisotropic constitutive dyadics, and
\be{Bianc}
\vtJ = \vJ_{\rm imp}-i\w \vP_{\rm imp}
\ee
\be{Biand}
\vtM = -i\w\mu_0 \vM_{\rm imp}
\ee
\end{subequations}
are referred to as impressed electric and magnetic currents, respectively, all of which can be functions of position $\vr$ and frequency $\w$.   The $\dep$ in (\ref{Biana}) equals the usual permittivity dyadic minus the conductivity dyadic $\dsig/(i\w)$.   In a scattering problem, the impressed currents are the sources of the incident fields.  They may reside inside as well as outside the scatterer.  The bianisotropic constitutive relations for $\vP$ and $\vM$ can be deduced from (\ref{2'}) and (\ref{Bian}).  The vectors $(\vE, \vD, \vB, \vH, \vJ, \vP,  \vM)$ denote the total  (induced plus impressed or, equivalently, incident plus scattered) fields, current, and polarizations.  If there are no impressed (incident) currents and fields, all the induced (scattered) sources and fields are also zero.
\par
By combining (\ref{1})-(\ref{Bian}) in different ways, bilinear relationships will be derived.  Those that require reciprocity relations are appropriately referred to as ``reciprocity theorems'' in conformity with the prevailing terminology popularized in acoustics by Rayleigh \cite{Rayleigh}, although Helmholtz mentions the term ``Reciprocit\"atsgesetz'' (reciprocity law)  in Volume 1 (first published in 1856) of his Handbuch der Physiologischen Optik \cite{Helmholtz1867} and in his 1860 paper \cite{Helmholtz1860}.  Lorentz doesn't mention the term ``reciprocal'' or ``reciprocity'' in his 1896 paper \cite{Lorentz1896}.
\subsection{The Lorentz Reciprocity and Lorentz-Like Equivalent-Current Bilinear Theorems\lbl{LRT}}
Let $(\vE_1,\vH_1,\vtJ_1,\vtM_1)$ and $(\vE_2,\vH_2,\vtJ_2,\vtM_2)$ be two sets of fields and impressed currents satisfying Maxwell's equations in  (\ref{2})-(\ref{2''}) with the bianisotropic constitutive relations in (\ref{Bian}).  Then with $\vT = \vE_1$ and $\vQ = \vE_2$ in (\ref{1}), we find, using Maxwell's equations with (\ref{Bian}),  and the double curl equations in (\ref{2vw}), the following electromagnetic bilinear relationship\footnote{\lbl{footrec}The bilinear relationship in (\ref{3}) defines ``Lorentz reciprocity'' \cite[sec. 5.5]{Kongbook}.    It holds for linear local (spatially nondispersive) bianisotropic material if and only if the ``reciprocity relations'' in (\ref{Bianr}) are satisfied.  Nonlinear constitutive relationships between the induced polarizations ($\vP$, $\vM$) and fields ($\vE, \vH$)  cannot satisfy (\ref{3})  for all fields and impressed currents and, thus, nonlinear materials are always Lorentzian  nonreciprocal.  For linear spatially dispersive (nonlocal) bianisotropic media, Lorentz reciprocity in (\ref{3}) can still hold under reciprocity relations similar to those in (\ref{Bianr}) but for nonlocal constitutive parameters defined for two positions over all space, for example, $\dep(\vr,\vr') = \dep^\mft(\vr',\vr)$ \cite{Yaghreci}.}
\bea{3}
\int\limits_S(\vE_1\times\vH_2 - \vE_2\times\vH_1)\cdot\vnh\,dS\hspace{25mm}\nonumber\\
 =\! \int\limits_V[\vE_2\cdot\vtJ_1 - \vE_1\cdot\vtJ_2 - (\vH_2\cdot\vtM_1 - \vH_1\cdot\vtM_2)]dV\hspace{-2mm}
\eea
provided the bianisotropic material satisfies the reciprocity relations (or the second set of fields is for the corresponding adjoint material),\footnote{Some materials, like gyrotropic media, satisfy the Lorentz reciprocity theorem in (\ref{3}) if and only if their static bias magnetic fields are reversed for one of the two sets of fields and impressed currents \cite{Onsager}.  This reversal of static bias magnetic fields can be explicitly included in the reciprocity relations by making the constitutive dyadics and their transpose dyadics functions of the static bias magnetic field $(\vB_0)$ and its negative $(-\vB_0)$, respectively, as was originally done by Casimir for special electrical circuits \cite{Casimir} and for bianisotropic material in a more recent paper on electromagnetic nonreciprocity \cite{Caloz}.  In the present paper, if this static-bias nonreciprocity is present, the static bias magnetic field and its negative will be assumed implicitly in the constitutive dyadics and their transpose (or adjoint-material) dyadics, respectively, to restore reciprocity.} namely that the bianisotropic constitutive dyadics obey
\be{Bianr}
\dep = \dep^{\mft},\;\;\;\dmu = \dmu^{\mft},\;\;\;\dnu = -\dtau^{\mft}
\ee
where $\mft$ indicates the transpose dyadic.   
\par
This reciprocity theorem was first derived by Lorentz in 1896 for reciprocal anisotropic media with $\vtM = 0$ \cite{Lorentz1896}.    
The reciprocity theorem in (\ref{3}) was derived by Schelkunoff for scalar inhomogeneous permittivity and permeability in his 1943 book \cite[sec. 11.10]{Schelkunoff}.    
 It was derived in the first edition of Collin's 1960 book for reciprocal anisotropic media \cite[sec. 1.9]{Collin}.  For reciprocal bianisotropic material with $\vtM =0$, (\ref{3}) can be found in Kong and Cheng's 1970 paper \cite{KongFeb1970}, and with both $\vtM$ and $\vtJ$ nonzero in the 2007 second edition of Van Bladel's book \cite[sec. 8.6.1]{Bladel}.  If $S$ encloses part or all of a  bianisotropic scatterer with no incident (impressed) currents inside $S$ (in $V$), then the volume integral in (\ref{3}) is zero, and thus the surface integral in (\ref{3}) is zero.
\par
If the impressed and induced sources are confined to a  volume of finite extent, letting $S$ be a sphere of infinite radius shows that, because the fields obey the outgoing radiation condition, the surface integral in (\ref{3}) is zero.  Then applying (\ref{3}) to any annular volume outside the impressed currents, but not necessarily outside the induced sources, with the outer free-space surface of the annular volume approaching an infinite radius, proves that the surface integral in (\ref{3}) is zero for any surface $S$ outside the impressed currents.  Then for any volume in (\ref{3}) with its surface $S$ outside the impressed currents, the left-hand side of (\ref{3}) is zero and, thus, the right-hand side of (\ref{3}) is zero, that is
\begin{subequations}
\lbl{4}
\be{4a}
\int\limits_S(\vE_1\times\vH_2 - \vE_2\times\vH_1)\cdot\vnh\,dS = 0
\ee
\be{4b}
\int\limits_V[\vE_2\cdot\vtJ_1 - \vE_1\cdot\vtJ_2 -(\vH_2\cdot\vtM_1 - \vH_1\cdot\vtM_2)]dV = 0
\ee
\end{subequations}
for $S$ outside (or inside) all the impressed currents.\footnote{As an interesting aside, it is noted that the fields outside the sources of any finite-extent radiator can be produced by electric and magnetic surface currents $\vnh\times\vH$ and $-\vnh\times\vE$, respectively, on a closed surface $S$ in free space surrounding the sources (Love's equivalence principle \cite{Love}).  If these equivalent  electric and magnetic surface currents are substituted for $\vtJ$ and $\vtM$ in the null volume integral of (\ref{4b}), the null surface integral in (\ref{4a}) is recovered.}
\par
Lorentz lets $S$ become an infinitely large sphere to argue that the integral in (\ref{4a}) is zero and thus obtains (\ref{4b}) for reciprocal anisotropic media with $\vtM = 0$ \cite{Lorentz1896}.  The equivalent of (\ref{4b}) was mentioned earlier without proof for the voltages and currents in two different parts of an electrical circuit in Rayleigh's 1877 book \cite[p. 155]{Rayleigh}.   In 1924, Carson \cite{Carson}, apparently unaware of Lorentz's 1896 paper \cite{Lorentz1896}, derived (\ref{4}) in free space with $\vtM=0$.   The earliest reference I have found for (\ref{4}) with both the electric and magnetic impressed currents is Schelkunoff's 1943 book, where (\ref{4}) is derived for scalar inhomogeneous permittivity and permeability \cite[sec. 11.10]{Schelkunoff}.  In their 1970 paper, Kong and Cheng derived (\ref{4}) in reciprocal bianisotropic media with $\vtM=0$ \cite{KongFeb1970}.   Van Bladel derived (\ref{4}) for reciprocal anisotropic media with both $\vtM$ and $\vtJ$ nonzero in the 1964 first edition (revised 1985) of his book, and for reciprocal bianisotropic media in the 2007 second edition \cite[sec. 8.3 and sec. 8.6.1]{Bladel}.    The surface integral equation in (\ref{4a}) was derived by Dicke in 1948 \cite[sec. 5.10]{Dicke} and Kerns in 1949 \cite{Kerns1949} for scalar and reciprocal anisotropic materials in waveguide junctions, respectively; Kerns extended (\ref{4a}) for waveguide junctions as well as antennas and scatterers to reciprocal (and adjoint) bianisotropic media in his 1972 NBS report \cite{Kerns1972} and in his 1981 book \cite[secs. I-5.5, I-6.3, II-1.5, II-5.1]{Kerns}.\footnote{Green's-function reciprocity theorems for electroacoustic transducers were derived by Foldy and Primakoff  for scalar constitutive parameters \cite{F&P}.    Yaghjian generalized (\ref{4}) to electroacoustic transducers for reciprocal bianisotropic constitutive dyadics \cite{Y-el}.  In particular, (\ref{4a}) generalizes to
\be{4arbel}
\int\limits_S(\vE_1\times\vH_2 - \vE_2\times\vH_1)\cdot\vnh\,dS + \int\limits_S(\vu_1\cdot\dT_2 - \vu_2\cdot\dT_1)\cdot\vnh\,dS = 0
\ee
where $\vu$ is the acoustic velocity and $\dT$ the electroacoustic stress dyadic of the reciprocal electroacoustic media as defined in \cite{Y-el, Y-el2}.
}    In 1960, de Hoop derived (\ref{4a}) for reciprocal anisotropic scatterers \cite{Hoop1960}.    As mentioned above for scatterers, the surface integral in (\ref{3}) is always zero (to give (\ref{4a})) if there are no impressed (incident) currents in $V$.   Rumsey refers to any one of the scalar-product coupling volume integrals in (\ref{4b}), for example, $\int_V(\vE_2\cdot\vtJ_1 - \vH_2\cdot\vtM_1 )dV$, as the ``reaction''  between the fields and sources \cite{Rumsey}.
\subsubsection{The Lorentz-Like Equivalent-Current Bilinear Theorems\lbl{TCBT}}\mbox{}\\[-4mm]
\par
Before leaving this section on Lorentz reciprocity, a bilinear theorem will be derived in terms of the impressed plus induced equivalent currents, analogous to the Lorentz reciprocity theorems in (\ref{4}), but without requiring reciprocity relations.   Writing the Maxwellian equations from (\ref{2}) and (\ref{2'}) as
\begin{subequations}
\lbl{2PM}
\be{2PMa}
\nabla\times\vE =  i\w \vB 
\ee
\be{PM2b}
\nabla\times\vB =  -i\w\mu_0\eps_0\vE   +\mu_0\vJ_{eq}
\ee
\end{subequations}
where the impressed plus induced equivalent currents are given by
\begin{subequations}
\lbl{PM}
\be{PMa}
\vJ_{eq} = \vJ - i\w \vP + \nabla\times\vM
\ee
\be{PMb}
\vJ_P = \vJ - i\w \vP
\ee
\end{subequations}
one finds for two sets of equivalent currents and fields
\bea{4PM'}
&&\hspace{-5mm}\int\limits_S(\vE_1\times\vB_2 - \vE_2\times\vB_1)\cdot\vnh\,dS \nonumber\\
&&=\mu_0\int\limits_V(\vE_2\cdot\vJ_{eq1} - \vE_1\cdot\vJ_{eq2})dV.
\eea
For $S$ lying outside (or inside) all the sources (impressed plus induced)
\begin{subequations}
\lbl{4PM}
\be{4PMa}
\int\limits_S(\vE_1\times\vB_2 - \vE_2\times\vB_1)\cdot\vnh\,dS = 0\\[-3mm]
\ee
\bea{4PMb}
&&\int\limits_V(\vE_2\cdot\vJ_{eq1} - \vE_1\cdot\vJ_{eq2})dV\\
&&\hspace{-8mm}=\! \int\limits_V\![\vE_2\cdot\vJ_{P1}\! -\! \vE_1\cdot\vJ_{P2} \! +\! i\w (\vB_2\cdot\vM_1 \!-\! \vB_1\cdot\vM_2)]dV\!=\!0.\nonumber
\eea
\end{subequations}
No reciprocity relations are invoked in the derivation of the bilinear equations in (\ref{4PM'}) and (\ref{4PM}), for which, as fundamental as they are, I have not found a reference that contains them.
\subsection{The Fel'd--Tai Reciprocity and Fel'd--Tai-Like Equivalent-Current Bilinear Theorems\lbl{FTR}}
The Lorentz reciprocity theorem (\ref{3}) was derived by choosing $\vT = \vE_1$ and $\vQ = \vE_2$ in (\ref{1}).  Choosing $\vT = \vH_1$ and $\vQ = \vH_2$ in (\ref{1}) yields the same Lorentz reciprocity theorem  (\ref{3}).  However, choosing $\vT = \vE_1$ and $\vQ = \vH_2$ in (\ref{1}) (or vice versa) and utilizing Maxwell's equations (\ref{2})-(\ref{2''}) with the bianisotropic constitutive relations in (\ref{Bian}), and the double curl equations in (\ref{2vw}), as was done above to derive the Lorentz reciprocity theorem (\ref{3}), one obtains a ``complementary'' reciprocity theorem (in the terminology of Tai \cite{Tai1992}), namely
\bea{3'}
&&\hspace{-8mm}-\int\limits_S(\vE_1\times\vE_2 - Z_0^2\vH_1\times\vH_2)\cdot\vnh\,dS\\
&&\hspace{-5mm} =\!\! \int\limits_V[\vE_2\cdot\vtM_1\! - \!\vE_1\cdot\vtM_2\! +\! Z_0^2(\vH_2\cdot\vtJ_1\! -\! \vH_1\cdot\vtJ_2)]dV\nonumber
\eea
provided the bianisotropic constitutive dyadics obey the complementary reciprocity relations
\be{Bianra}
\dmu = Z_0^2\dep^{\mft} ,\;\;\;\dtau = \dtau^{\mft},\;\;\;\dnu = \dnu^{\mft}
\ee
(or the second set of fields is for the corresponding adjoint material).  The impedance of free space is denoted by $Z_0$.   These complementary reciprocity relations are required for the complementary reciprocity theorem in (\ref{3'})  to hold.   In other words, the bilinear relationship (\ref{3'}) defines ``Fel'd--Tai (complementary) reciprocity'' which holds if and only if the relations in (\ref{Bianra}) hold; hence (\ref{Bianra}) are called ``complementary reciprocity relations'' (see Footnote \ref{footrec}).
The bianisotropic reciprocity relations in (\ref{Bianr}) and (\ref{Bianra}) are not equivalent but both can be satisfied simultaneously, in which case both (\ref{3}) and (\ref{3'}) would hold.  Both (\ref{Bianr}) and (\ref{Bianra}) hold in free space.   If $S$ encloses part or all of a  bianisotropic scatterer with no incident (impressed) currents inside $S$ (in $V$), then the volume integral in (\ref{3'}) is zero, and thus the surface integral in (\ref{3'}) is zero.
\par
The complementary reciprocity theorem in (\ref{3'}) was derived for scalar permittivity and permeability constants by Fel'd in 1992 \cite{Feld1992} and in the same year by Tai but with Tai having $\vtM=0$ \cite{Tai1992}.   For bianisotropic dyadics obeying the complementary reciprocity relations in (\ref{Bianra}), this general complementary reciprocity theorem in (\ref{3'}) has evidently not been previously derived.
\par
As with the Lorentz reciprocity theorem, if the impressed and induced sources are in a  volume of finite extent, letting $S$ be a sphere of infinite radius shows that, because the fields obey the outgoing radiation condition, the surface integral in (\ref{3'}) is zero.  Then applying (\ref{3'}) to any annular volume outside the impressed currents with the outer free-space surface of the annular volume approaching an infinite radius proves that the surface integral in (\ref{3'}) is zero for any surface $S$ outside the impressed currents.  Then for any volume in (\ref{3'}) with its surface $S$ outside the impressed currents, the left-hand side of (\ref{3'}) is zero and, thus, the right-hand side of (\ref{3'}) is zero, that is
\begin{subequations}
\lbl{4'}
\be{4'a}
\int\limits_S(\vE_1\times\vE_2 - Z_0^2\vH_1\times\vH_2)\cdot\vnh\,dS = 0
\ee
\be{4'b}
\int\limits_V[\vE_2\cdot\vtM_1\! -\! \vE_1\cdot\vtM_2\! +\! Z_0^2(\vH_2\cdot\vtJ_1\! - \!\vH_1\cdot\vtJ_2)]dV = 0.
\ee
\end{subequations}
Note that the complementary Fel'd--Tai volume reciprocity theorem in (\ref{4'b}) can be obtained by replacing the $\vtJ$'s with $\vtM$'s, and the $\vtM$'s with $-Z_0^2\vtJ$'s, in the Lorentz volume reciprocity theorem (\ref{4b}).
As mentioned above for scatterers, the surface integral in (\ref{3'}) is always zero (to give (\ref{4'a})) if there are no impressed (incident) currents in $V$.   
For scalar permittivity and permeability constants, Fel'd  \cite{Feld1992} obtains (\ref{4'}) and Tai implies that (\ref{4'}) would hold (with $\vtM=0$) but does not write (\ref{4'}) down explicitly in his paper \cite{Tai1992}.  Evidently, (\ref{4'}) has not been previously derived for bianisotropic material obeying the complementary reciprocity relations in (\ref{Bianra}).
\subsubsection{The Fel'd--Tai-Like Equivalent-Current Bilinear Theorems\lbl{FTCBT}}\mbox{}\\[-4mm]
\par
The following Fel'd--Tai-like equivalent-current bilinear theorems that do not require reciprocity relations can be derived in the same way as the Lorentz-like equivalent-current bilinear theorems.  One finds for two sets of equivalent currents and fields
\bea{F4PM'}
&&\hspace{-5mm}\eps_0\int\limits_S(\vE_1\times\vE_2 - c^2\vB_1\times\vB_2)\cdot\vnh\,dS \nonumber\\
&&=\int\limits_V(\vB_1\cdot\vJ_{eq2} - \vB_2\cdot\vJ_{eq1})dV
\eea
where $c$ is the free-space speed of light.
For $S$ lying outside (or inside) all the sources (impressed plus induced)
\begin{subequations}
\lbl{F4PM}
\be{F4PMa}
\int\limits_S(\vE_1\times\vE_2 - c^2\vB_1\times\vB_2)\cdot\vnh\,dS = 0
\ee
\be{F4PMb}
\int\limits_V(\vB_1\cdot\vJ_{eq2} - \vB_2\cdot\vJ_{eq1})dV= 0.
\ee
\end{subequations}
No reciprocity relations are invoked in the derivation of the bilinear equations in (\ref{F4PM'}) and (\ref{F4PM}).    I have not found a reference that contains these equations.
\subsection{The Conjugate Reciprocity and Equivalent-Current Bilinear Theorems\lbl{CCT}}
The complex conjugate can be taken of the Lorentz reciprocity equations (\ref{3})--(\ref{4}) and the Fel'd--Tai reciprocity equations (\ref{3'})--(\ref{4'}), but the resulting equations are trivially related to the original equations in the sense that they give no additional physical information about the electromagnetic system to which they are applied.  However, if only one of the sets of fields and impressed currents, say the second set, is complex conjugated (superscript *) to give $(\vE^*_2,\vH^*_2,\vtJ^*_2,\vtM^*_2)$, then significantly different reciprocity theorems result.
\par
To derive these general ``conjugate\footnote{The ``conjugate'' designation merely refers herein to a bilinear reciprocity integral where one of the vectors in the integrand's dot or cross products is complex conjugated.} reciprocity theorems,'' take the complex conjugate of the Maxwellian equations (\ref{2})--(\ref{2''}) with the bianisotropic constitutive relations in (\ref{Bian}), and the double curl equations in (\ref{2vw}), for the second set of fields and impressed currents; then note that these conjugate equations are obtained from the original equations with $(\vE^*_2,-\vH^*_2,-\vtJ^*_2,\vtM^*_2)$ replacing $(\vE_2,\vH_2,\vtJ_2,\vtM_2)$.  With these replacements, (\ref{3}) and (\ref{3'}) become what one could call the conjugate Lorentz and Fel'd--Tai reciprocity theorems
\bea{3cc}
-\int\limits_S(\vE_1\times\vH^*_2 + \vE^*_2\times\vH_1)\cdot\vnh\,dS\hspace{25mm}\nonumber\\
 =\!\! \int\limits_V[\vE^*_2\cdot\vtJ_1 \!+\! \vE_1\cdot\vtJ^*_2\! +\!(\vH^*_2\cdot\vtM_1\! +\! \vH_1\cdot\vtM^*_2)]dV
\eea
and
\bea{3'cc}
&&\hspace{-5mm}-\int\limits_S(\vE_1\times\vE^*_2 + Z_0^2\vH_1\times\vH^*_2)\cdot\vnh\,dS\\
&&\hspace{-5mm} = \!\!\int\limits_V\![\vE^*_2\cdot\vtM_1\! -\! \vE_1\cdot\vtM^*_2\!-\! Z_0^2(\vH^*_2\cdot\vtJ_1\! - \!\vH_1\cdot\vtJ^*_2)]dV\nonumber
\eea
under the conjugate reciprocity relations
\be{Bianrh}
\dep= \dep^{\mft*},\;\;\;\dmu = \dmu^{\mft*},\;\;\;\dnu = \dtau^{\mft*}
\ee
for (\ref{3cc}) and the complementary conjugate reciprocity relations
\be{Bianrah}
\dmu = Z_0^2\dep^{\mft*},\;\;\;\dtau = -\dtau^{\mft*}\ ,\;\;\;\dnu =- \dnu^{\mft*}
\ee
for (\ref{3'cc}).  The bianisotropic reciprocity relations in (\ref{Bianrh}) imply that the medium is lossless.\footnote{This can be proven by letting $(\vE_2,\!\vH_2)\!\!=\!\!(\vE_1,\!\vH_1)$ and $(\vtJ_2,\!\vtM_2)\!\!=\!\!(\vtJ_1,\!\vtM_1)$ in (\ref{3cc}), to convert (\ref{3cc}) to the real part of Poynting's complex theorem.  Since the volume integral with the impressed currents in this Poynting's theorem is zero under the conjugate reciprocity relations in (\ref{Bianrh}) if the impressed currents lie outside the volume (which can be infinitesimally small), the medium is lossless everywhere.}   These reciprocity relations in (\ref{Bianrh}) and (\ref{Bianrah}) are not equivalent but both can be satisfied simultaneously, in which case both (\ref{3cc}) and (\ref{3'cc}) would hold.  Both (\ref{Bianrh}) and (\ref{Bianrah}) hold in free space.     If $S$ encloses part or all of a  bianisotropic scatterer with no incident (impressed) currents inside $S$ (in $V$), then the volume integrals in (\ref{3cc}) and (\ref{3'cc}) are zero, and thus the surface integrals in (\ref{3cc}) and (\ref{3'cc}) are zero.
\par
Kong \cite{KongSep1972} refers to Tellegen's 1948 paper \cite{Tellegen} as the origin of the lossless bianisotropic relations in  (\ref{Bianrh}), although neither Kong nor Tellegen derives the lossless conjugate reciprocity theorem in (\ref{3cc}).    The conjugate reciprocity theorem in (\ref{3cc}) under the lossless relations in (\ref{Bianrh})  was obtained by Zhao in 1987  for anisotropic media \cite{Zhao}, and for bianisotropic media in Van Bladel's 2007 second edition of his book \cite[sec. 8.6.2]{Bladel}; see also \cite{P&S}.    
\par
The conjugate reciprocity theorem in (\ref{3'cc}) was first derived by Fel'd in 1992 for scalar permittivity and permeability constants \cite{Feld1992}.  Its derivation here under the complementary conjugate bianisotropic reciprocity relations in (\ref{Bianrah}) is evidently new.
\par
It is emphasized that all the fields and impressed currents in the conjugate Lorentz reciprocity theorem (\ref{3cc}) and the conjugate Fel'd--Tai reciprocity theorem (\ref{3'cc}) are causal and thus the surface integrals in these equations are not generally zero for radiation fields (as a simple evaluation of the surface integrals for the far fields shows).   The surface integrals can be zero for $S$ outside all impressed currents within the quasistatic-field approximation.
\subsubsection{The Conjugate Equivalent-Current Bilinear Theorems\lbl{CTCBT}}\mbox{}\\[-4mm]
\par
The conjugate form of the equivalent-current bilinear theorems can be found similarly to the corresponding Lorentz-like and Fel'd--Tai-like equivalent-current bilinear theorems in Sections \ref{TCBT} and \ref{FTCBT}, namely 
\bea{C3cc}
&&\hspace{-10mm}-\frac{1}{\mu_0}\int\limits_S(\vE_1\times\vB^*_2 + \vE^*_2\times\vB_1)\cdot\vnh\,dS\nonumber\\
&& = \int\limits_V(\vE^*_2\cdot\vJ_{eq1} + \vE_1\cdot\vJ^*_{eq2}) dV
\eea
and
\bea{C3'cc}
&&\hspace{-8mm}\eps_0\int\limits_S(\vE_1\times\vE^*_2 + c^2\vB_1\times\vB^*_2)\cdot\vnh\,dS\nonumber\\
&&=\int\limits_V (\vB^*_2\cdot\vJ_{eq1} - \vB_1\cdot\vJ^*_{eq2}) dV
\eea
with both the surface and volume integrals zero if $S$ is inside all the sources (impressed and induced).
 No reciprocity relations have been used to derive these equations, which I have not seen in the published literature.
\subsubsection{Acausal Conjugate Reciprocity Theorems\lbl{NHRT}}\mbox{}\\[-4mm]
\par
If either of the 1 or 2 (but not both) subscripted fields and impressed currents are acausal (inward radiating) fields and currents, then the surface integrals in (\ref{3cc}) and (\ref{3'cc}) are zero for $S$ outside (or inside) all the impressed currents and thus the volume integrals are equal to zero, that is
\begin{subequations}
\lbl{3ccn}
\be{3ccna}
\int\limits_S(\overset{a}{\vE}_1\times\vH^*_2 + \vE^*_2\times\overset{a}{\vH}_1)\cdot\vnh\,dS = 0
\ee
\be{3ccnb}
 \int\limits_V[\vE^*_2\cdot\overset{a}{\vtJ}_1 + \overset{a}{\vE}_1\cdot\vtJ^*_2 +(\vH^*_2\cdot\overset{a}{\vtM}_1 + \overset{a}{\vH}_1\cdot\vtM^*_2)]dV =0
\ee
\end{subequations}
for the bianisotropic lossless relations in (\ref{Bianrh})
and
\begin{subequations}
\lbl{3'ccn}
\be{3'ccna}
\int\limits_S(\overset{a}{\vE}_1\times\vE^*_2 + Z_0^2\overset{a}{\vH}_1\times\vH^*_2)\cdot\vnh\,dS =0
\ee
\be{3'ccnb}
\int\limits_V[\vE^*_2\cdot\overset{a}{\vtM}_1 \!-\! \overset{a}{\vE}_1\cdot\vtM^*_2\! -\! Z_0^2(\vH^*_2\cdot\overset{a}{\vtJ}_1 \!-\! \overset{a}{\vH}_1\cdot\vtJ^*_2)]dV \!=\!0
\ee
\end{subequations}
for the complementary conjugate bianisotropic reciprocity relations in (\ref{Bianrah}), 
where the overset $a$ denotes the acausal or advanced-potential fields and sources.
\par
The acausal conjugate reciprocity theorems in (\ref{3ccn}) were derived in Rumsey's 1963 paper for lossless anisotropic media \cite{Rumsey1963}, and in Van Bladel's book for lossless bianisotropic media \cite[sec. 8.6.2]{Bladel}.   I have not been able to find a prior reference for the acausal conjugate equations in  (\ref{3'ccn}).    For unbounded free-space volumes outside sources with compact support, these acausal conjugate reciprocity theorems involve unphysical acausal incoming far fields and thus they remain mathematical curiosities with limited practical application to antennas radiating in free space.  They are included here primarily as a bridge to the acausal theorems of Rumsey and Van Bladel.
\section{Time-Domain Reciprocity and Equivalent-Current Bilinear Theorems\lbl{TDR}}
Time-domain ``convolution'' and ``correlation'' reciprocity theorems can be obtained directly from the frequency-domain Lorentz and Fel'd--Tai reciprocity and equivalent-current bilinear theorems, and their associated conjugate theorems, using the Fourier convolution theorem and its modification for complex-conjugated frequency-domain functions.  Defining Fourier transform pairs between frequency-domain functions $f(\w)=f^*(-\w)$ and real time-domain functions $\mathfrak{f}(t)$  as
\begin{subequations}
\lbl{FT}
\be{FTt}
\mathfrak{f}(t) = \int\limits_{-\infty}^{+\infty}f(\w)e^{-i\w t} d\w
\ee
\be{FTw}
f(\w) = \frac{1}{2\pi}\int\limits_{-\infty}^{+\infty}\mathfrak{f}(t)e^{i\w t} dt
\ee
\end{subequations}
one has the Fourier convolution theorem in the form \cite[eq. (5.89)]{H&Y}
\bea{FC}
\int\limits_{-\infty}^{+\infty} f(\w)g(\w)e^{-i\w t} d\w =  \frac{1}{2\pi}\int\limits_{-\infty}^{+\infty} \mathfrak{f}(t-t')\mathfrak{g}(t') dt'
\eea
and the related  Fourier conjugate convolution or correlation theorem
\bea{FCc}
\int\limits_{-\infty}^{+\infty} f(\w)g^*(\w)e^{-i\w t} d\w =  \frac{1}{2\pi}\int\limits_{-\infty}^{+\infty} \mathfrak{f}(t+t')\mathfrak{g}(t') dt'
\eea
where $\mathfrak{f}(t)$ and $\mathfrak{g}(t)$ are real time functions.\footnote{An easy way to prove (\ref{FCc}) is to note from the complex conjugate of (\ref{FTt}) that for real $\mathfrak{g}(t)$
\be{fpr}
\mathfrak{g}(-t) = \int_{-\infty}^{+\infty} g^*(\w) e^{-i\w t} d\w.
\ee
With $g^*(\w)$ and $\mathfrak{g}(-t)$ replacing  $g(\w)$ and $\mathfrak{g}(t)$ in (\ref{FC}), the change of the integration variable from $t'$ to $-t'$ yields (\ref{FCc}).}
\par
Although the time-domain and frequency-domain theorems are derivable from each other through Fourier transformations, each domain has separate useful applications in the same way that the time- and frequency-domain versions of Maxwell's equations have separate useful applications.
\subsection{Time-Domain Lorentz  Reciprocity and Lorentz-Like Equivalent-Current Bilinear Convolution Theorems\lbl{TLRT}}
Applying the Fourier convolution theorem in (\ref{FC}) to the Lorentz reciprocity theorem in (\ref{3})--(\ref{4}) immediately gives for bianisotropic media satisfying the reciprocity relations in (\ref{Bianr}) at every frequency
\bea{3td}
&&\hspace{-6mm}\int\limits_{-\infty}^{+\infty}\!\!\int\limits_S[\vcE_1(t-t')\!\times\!\vcH_2(t') - \vcE_2(t-t')\!\times\!\vcH_1(t')]\cdot\vnh\,dSdt'\nonumber\\
&&\hspace{-5mm}=\int\limits_{-\infty}^{+\infty}\!\! \int\limits_V\bigg[\vcE_2(t-t')\cdot\tsJ_1(t') - \vcE_1(t-t')\cdot\tsJ_2(t')\nonumber\\
&&\hspace{-3mm}-\Big(\vcH_2(t\!-\!t')\!\cdot\!\tsM_1(t')\! -\! \vcH_1(t\!-\!t')\!\cdot\!\tsM_2(t')\Big)\bigg]dVdt'
\eea
and for $S$ lying outside (or inside) all the impressed currents
\begin{subequations}
\lbl{4td}
\be{4tda}
\hspace{1mm}\int\limits_{-\infty}^{+\infty}\!\!\int\limits_S[\vcE_1(t\!-\!t')\!\times\!\vcH_2(t') \!-\! \vcE_2(t\!-\!t')\!\times\!\vcH_1(t')]\cdot\vnh\,dSdt'\! =\! 0
\ee
\bea{4tdb}
&&\hspace{-5mm}\int\limits_{-\infty}^{+\infty}\!\! \int\limits_V\bigg[\vcE_2(t-t')\cdot\tsJ_1(t') - \vcE_1(t-t')\cdot\tsJ_2(t')\\
&&\hspace{-6mm}-\Big(\vcH_2(t\!-\!t')\!\cdot\!\tsM_1(t')\! -\! \vcH_1(t\!-\!t')\!\cdot\!\tsM_2(t')\Big)\bigg]dVdt' = 0\nonumber
\eea
\end{subequations}
where all the script vectors in these equations are functions of the space variable $\vr$ as well as the time.  The surface integral in (\ref{3td}) is always zero (to give (\ref{4tda})) if there are no impressed (incident) currents in $V$.
These time-domain Lorentz reciprocity theorems were derived by Cheo in 1965 for $S$ surrounding  all the impressed currents in reciprocal linear anisotropic media with $\tsM$ =0 \cite{Cheo}.  They were derived by Kong in 1970 for reciprocal and adjoint bianisotropic media with  $\tsM=0$ \cite{KongDec1970}.   The time-domain equation (\ref{4tda}) was derived earlier in 1960 by Goubau for $S$ surrounding all the impressed currents in reciprocal anisotropic media \cite{Goubau}.  The general form of the time-domain Lorentz reciprocity theorem in (\ref{3td}) can be found in the 1987 article by de Hoop who calls this equation the time-convolution reciprocity theorem \cite{DeHoop}.  De Hoop derives (\ref{3td}) for impressed currents 1 in anisotropic media and impressed currents 2 in the adjoint anisotropic media but does not derive the null equations in (\ref{4td}).
\subsubsection{Time-Domain Lorentz-Like Equivalent-Current Bilinear Convolution Theorems\lbl{TDTLRT}}\mbox{}\par
In like fashion,  the Fourier convolution theorem in (\ref{FC}) can be applied to the Lorentz-like equivalent-current bilinear theorems in (\ref{4PM'})--(\ref{4PM}) to immediately obtain\\[-5mm]
\bea{4PMbi'}
&&\hspace{-9mm}\int\limits_{-\infty}^{+\infty}\!\!\int\limits_S[\vcE_1(t-t')\!\times\!\vcB_2(t')\! -\! \vcE_2(t-t')\!\times\!\vcB_1(t')]\cdot\vnh\,dSdt'\nonumber \\[-1mm]
&&\hspace{-11mm}=\!\mu_0\!\!\!\int\limits_{-\infty}^{+\infty}\!\!\int\limits_V[\vcE_2(t\!-\!t')\!\cdot\!\vcJ_{\!\!eq1}(t')\! - \!\vcE_1(t\!-\!t')\!\cdot\!\vcJ_{\!\!eq2}(t')]dVdt'.
\eea
For $S$ lying outside (or inside) all the sources (impressed plus induced)
\begin{subequations}
\lbl{4PMbi}
\be{4PMbia}
\int\limits_{-\infty}^{+\infty}\!\!\int\limits_S[\vcE_1(t-t')\!\times\!\vcB_2(t') - \vcE_2(t-t')\!\times\!\vcB_1(t')]\cdot\vnh\,dSdt' \!=\! 0\\[-5mm]
\ee
\bea{4PMbib}
&&\hspace{-5mm}\int\limits_{-\infty}^{+\infty}\!\!\int\limits_V[\vcE_2(t-t')\!\cdot\!\vcJ_{\!\!eq1}(t') - \vcE_1(t-t')\!\cdot\!\vcJ_{\!\!eq2}(t')]dVdt'\nonumber\\
&&\hspace{-5mm}=\int\limits_{-\infty}^{+\infty}\!\! \int\limits_V[\vcE_2(t-t')\cdot\vcJ_{\!P1}(t') - \vcE_1(t-t')\cdot\vcJ_{\!P2}(t')\\
&&\hspace{-7mm}- \vcB_2(t\!-\!t')\!\cdot\!\frac{\partial\vcM_1}{\partial t'}(t') + \vcB_1(t\!-\!t')\!\cdot\!\frac{\partial\vcM_2}{\partial t'}(t')]dVdt'=0.\nonumber
\eea
\end{subequations}
No reciprocity relations are invoked in the derivation of the bilinear equations in (\ref{4PMbi'}) and (\ref{4PMbi}), and yet I have not found a reference that contains them.
\subsection{Time-Domain Fel'd--Tai  Reciprocity and Fel'd--Tai-Like Equivalent-Current Bilinear Convolution Theorems\lbl{TFTRT}}
Similarly, applying the Fourier convolution theorem in (\ref{FC}) to the Fel'd--Tai reciprocity theorem in (\ref{3'})--(\ref{4'}) yields for bianisotropic media satisfying the complementary reciprocity relations in (\ref{Bianra}) at every frequency
\bea{3tdf}
&&\hspace{-6mm}\int\limits_{-\infty}^{+\infty}\!\!\int\limits_S[\vcE_1(t-t')\!\times\!\vcE_2(t') \!-\! Z_0^2\vcH_1(t-t')\!\times\!\vcH_2(t')]\!\cdot\!\vnh\,dSdt'\nonumber\\
&&\hspace{-5mm}=\!-\!\!\int\limits_{-\infty}^{+\infty}\!\! \int\limits_V\!\bigg[\vcE_2(t-t')\cdot\tsM_1(t')\! -\! \vcE_1(t-t')\cdot\tsM_2(t')\nonumber\\
&&\hspace{-7mm}+Z_0^2\Big(\vcH_2(t-t')\cdot\tsJ_1(t') - \vcH_1(t-t')\cdot\tsJ_2(t')\Big)\bigg]dVdt'
\eea
and for $S$ lying outside (or inside) all the impressed currents
\begin{subequations}
\lbl{4tdf}
\be{4tdfa}
\hspace{1mm}\int\limits_{-\infty}^{+\infty}\!\!\int\limits_S\![\vcE_1(t\!-\!t')\!\times\!\vcE_2(t')\! - \!Z_0^2\vcH_1(t\!-\!t')\!\times\!\vcH_2(t')]\!\cdot\!\vnh\,dSdt'\! =\! 0
\ee
\bea{4tdfb}
&&\hspace{-8mm}\int\limits_{-\infty}^{+\infty}\!\! \int\limits_V\!\!\bigg[\vcE_2(t-t')\cdot\tsM_1(t')\! -\! \vcE_1(t-t')\cdot\tsM_2(t')\\
&&\hspace{-8mm}+Z_0^2\Big(\vcH_2(t-t')\!\cdot\!\tsJ_1(t') - \vcH_1(t-t')\!\cdot\!\tsJ_2(t')\Big)\bigg]dVdt' = 0.\nonumber
\eea
\end{subequations}
The surface integral in (\ref{3tdf}) is always zero (to give (\ref{4tdfa})) if there are no impressed (incident) currents in $V$.
As far as I am aware, these time-domain versions in (\ref{3tdf}) and (\ref{4tdf}) of the Fel'd--Tai frequency-domain reciprocity theorems have not appeared in the published literature and thus are new.
\subsubsection{Time-Domain Fel'd--Tai-Like Equivalent-Current Bilinear  Convolution Theorems\lbl{TDTFRT}}\mbox{}\par
Applying the Fourier convolution theorem in (\ref{FC}) to the Fel'd--Tai-like equivalent-current bilinear theorems in (\ref{F4PM'})--(\ref{F4PM}) yields 
\bea{F3tdf}
&&\hspace{-6mm}\eps_0\!\!\int\limits_{-\infty}^{+\infty}\!\!\int\limits_S[\vcE_1(t\!-\!t')\!\times\!\vcE_2(t') \!-\! c^2\vcB_1(t\!-\!t')\!\times\!\vcB_2(t')]\!\cdot\!\vnh\,dSdt'\nonumber\\
&&\hspace{-8mm}=\!\!\!\int\limits_{-\infty}^{+\infty}\!\!\int\limits_V\!\![ \vcB_1(t\!-\!t')\!\cdot\!\vcJ_{\!\!eq2}(t')-\vcB_2(t\!-\!t')\!\cdot\!\vcJ_{\!\!eq1}(t')]dV\!dt'
\eea
and for $S$ lying outside (or inside) all the sources (impressed or induced)
\begin{subequations}
\lbl{F4tdf}
\be{F4tdfa}
\int\limits_{-\infty}^{+\infty}\!\!\int\limits_S\!\![\vcE_1(t\!-\!t')\!\times\!\vcE_2(t') \!-\! c^2\vcB_1(t\!-\!t')\!\times\!\vcB_2(t')]\!\cdot\!\vnh\,dSdt'\! =\! 0
\ee
\be{F4tdfb}
\int\limits_{-\infty}^{+\infty}\!\!\int\limits_V\!\![ \vcB_1(t\!-\!t')\!\cdot\!\vcJ_{\!\!eq2}(t')-\vcB_2(t\!-\!t')\!\cdot\!\vcJ_{\!\!eq1}(t')]dVdt'\! =\! 0.
\ee
\end{subequations}
No reciprocity relations are required to derive these equations, which are evidently written here for the first time.
\subsection{Time-Domain  Reciprocity and Equivalent-Current Bilinear Correlation Theorems\lbl{TDHRT}}
The frequency-domain conjugate reciprocity theorems in (\ref{3cc}) and (\ref{3'cc}) can be converted to corresponding time-domain reciprocity theorems by applying the  Fourier  correlation theorem in (\ref{FCc})
to get for the bianisotropic conjugate reciprocity (lossless) relations in (\ref{Bianrh}) and complementary conjugate reciprocity relations in (\ref{Bianrah}), respectively, holding at every frequency
\bea{3tdH}
&&\hspace{-6mm}-\int\limits_{-\infty}^{+\infty}\!\!\int\limits_S[\vcE_1(t+t')\!\times\!\vcH_2(t')\! -\! \vcH_1(t+t')\!\times\!\vcE_2(t')]\cdot\vnh\,dSdt'\nonumber\\
&&\hspace{-5mm}=\int\limits_{-\infty}^{+\infty}\!\! \int\limits_V\bigg[\vcE_1(t+t')\cdot\tsJ_2(t') + \tsJ_1(t+t')\cdot\vcE_2(t')\nonumber\\
&&\hspace{-1mm}+\tsM_1(t\!+\!t')\!\cdot\!\vcH_2(t')\! +\! \vcH_1(t\!+\!t')\!\cdot\!\tsM_2(t')\bigg]dVdt'
\eea
and
\bea{3tdfH}
&&\hspace{-6mm}\int\limits_{-\infty}^{+\infty}\!\!\int\limits_S[\vcE_1(t\!+\!t')\!\times\!\vcE_2(t')\! +\! Z_0^2\vcH_1(t\!+\!t')\!\times\!\vcH_2(t')]\!\cdot\!\vnh\,dSdt'\nonumber\\
&&\hspace{-5mm}=\!-\!\!\int\limits_{-\infty}^{+\infty}\!\! \int\limits_V\! \bigg[\tsM_1(t+t')\cdot\vcE_2(t')\! -\! \vcE_1(t+t')\cdot\tsM_2(t')\nonumber\\
&&\hspace{-7mm}-Z_0^2\Big(\tsJ_1(t\!+\!t')\cdot\vcH_2(t')\! -\! \vcH_1(t\!+\!t')\cdot\tsJ_2(t')\Big)\bigg]dVdt'.
\eea
The surface integrals in (\ref{3tdH}) and (\ref{3tdfH}) are not generally zero for $S$ outside the impressed currents.
The time-domain correlation reciprocity theorem in (\ref{3tdH}) was derived in the 1987 paper by de Hoop for impressed currents 1 and 2 in anisotropic and adjoint anisotropic media, respectively \cite{DeHoop}.  I have not found the complementary time-domain correlation reciprocity theorem  in (\ref{3tdfH}) within the published literature.  The surface integrals in (\ref{3tdH}) and (\ref{3tdfH}) are always zero if there are no impressed (incident) currents in $V$.
\subsubsection{Time-Domain Equivalent-Current Bilinear Correlation Theorems\lbl{BTDNHRT}}\mbox{}\\[-4mm]
\par
The frequency-domain conjugate equivalent-current bilinear theorems in (\ref{C3cc}) and (\ref{C3'cc}) convert, with the help of the Fourier  correlation theorem in (\ref{FCc}), to 
\bea{B3tdH}
&&\hspace{-8mm}-\frac{1}{\mu_0}\!\!\int\limits_{-\infty}^{+\infty}\!\!\int\limits_S[\vcE_1(t+t')\!\times\!\vcB_2(t')\! -\! \vcB_1(t+t')\!\times\!\vcE_2(t')]\!\cdot\!\vnh\,dSdt'\nonumber\\
&&\hspace{-7mm}=\!\!\!\int\limits_{-\infty}^{+\infty}\!\! \int\limits_V\![\vcE_1(t\!+\!t')\!\cdot\!\vcJ_{\!\!eq2}(t')\! +\! \vcJ_{\!\!eq1}(t\!+\!t')\!\cdot\!\vcE_2(t')]dVdt'
\eea
and
\bea{B3tdfH}
&&\hspace{-7mm}\eps_0\!\!\int\limits_{-\infty}^{+\infty}\!\!\int\limits_S[\vcE_1(t\!+\!t')\!\times\!\vcE_2(t')\! +\! c^2\vcB_1(t\!+\!t')\!\times\!\vcB_2(t')]\!\cdot\!\vnh\,dSdt'\nonumber\\
&&\hspace{-8mm}\!=\!\!\!\int\limits_{-\infty}^{+\infty}\!\! \int\limits_V\![\vcJ_{\!\!eq1}(t\!+\!t')\!\cdot\!\vcB_2(t')\! -\! \vcB_1(t\!+\!t')\!\cdot\!\vcJ_{\!\!eq2}(t')]dV\!dt'\!.
\eea
The surface integrals in (\ref{B3tdH}) and (\ref{B3tdfH}) are not generally zero for $S$ outside the impressed and induced sources, but are zero if there are no sources inside $S$.  These time-domain bilinear correlation theorems are derived without requiring reciprocity relations since they involve the equivalent currents and not just the impressed or induced currents.
\subsubsection{Acausal Time-Domain Reciprocity Correlation Theorems\lbl{TDNHRT}}\mbox{}\\[-4mm]
\par
The frequency-domain acausal conjugate reciprocity theorems in (\ref{3ccn}) and (\ref{3'ccn}) convert to time-domain acausal reciprocity correlation  theorems by applying the Fourier correlation theorem in (\ref{FCc}).
If the 1 subscripted fields and impressed currents are acausal advanced-potential (inward radiating) fields and impressed currents, then for $S$ outside (or inside) all the impressed currents, we have for the lossless bianisotropic relations in (\ref{Bianrh}) at every frequency
\begin{subequations}
\lbl{3ccntd}
\be{3ccnatd}
\int\limits_{-\infty}^{+\infty}\!\!\int\limits_S[\overset{a}{\vcE}_1(t\!+\!t')\!\times\!\vcH_2(t')\! -\! \overset{a}{\vcH}_1(t\!+\!t')\!\times\!\vcE_2(t')]\cdot\vnh\,dSdt'\! = \!0
\ee
\bea{3ccnbtd}
&&\hspace{-10mm}\int\limits_{-\infty}^{+\infty}\!\! \int\limits_V\bigg[\overset{a}{\vcE}_1(t+t')\cdot\tsJ_2(t') + \overset{a}{\tsJ}_1(t+t')\cdot\vcE_2(t')\nonumber\\
&&\hspace{-15mm}+\overset{a}{\tsM}_1(t\!+\!t')\cdot\vcH_2(t') \!+\!\overset{a}{\vcH}_1(t\!+\!t')\cdot\tsM_2(t')\bigg]dVdt'=0
\eea
\end{subequations}
and for the complementary conjugate bianisotropic relations in (\ref{Bianrah}) at every frequency
\begin{subequations}
\lbl{3'ccntd}
\be{3'ccnatd}
\int\limits_{-\infty}^{+\infty}\!\!\int\limits_S\!\![\overset{a}{\vcE}_{\!1}(t\!+\!t')\!\times\!\vcE_2(t') \!+\! Z_0^2\overset{a}{\vcH}_1(t\!+\!t')\!\times\!\vcH_2(t')]\cdot\vnh\, dSdt'\!\! =\!0
\ee
\bea{3'ccnbtd}
&&\hspace{-4mm}\!\!\int\limits_{-\infty}^{+\infty}\!\! \int\limits_V\! \bigg[\overset{a}{\tsM}_1 (t+t')\cdot\vcE_2(t') - \overset{a}{\vcE}_1(t+t')\cdot\tsM_2(t')\\
&&\hspace{-7mm}-Z_0^2\Big(\overset{a}{\tsJ}_1(t+t')\cdot\vcH_2(t') - \overset{a}{\vcH}_1(t+t')\cdot\tsJ_2(t')\Big)\bigg] dVdt' =0\nonumber
\eea
\end{subequations}
where the overset $a$ denotes the acausal advanced-potential fields and impressed currents.  The acausal time-domain correlation reciprocity theorems in (\ref{3ccntd}) were derived in Welch's 1960 paper \cite{Welch} but only for scalar permittivity and permeability constants with $t=0$.   I have not seen the complementary acausal time-domain correlation reciprocity theorems (\ref{3'ccntd}) in the published literature.  Like the acausal frequency-domain conjugate reciprocity theorems in  (\ref{3ccn}) and (\ref{3'ccn}), these acausal time-domain correlation reciprocity theorems involve unphysical acausal incoming far fields and thus they remain mathematical curiosities with limited practical application to antennas radiating in free space.

\section{Reciprocity and Equivalent-Current Theorems Applied to Multiport Waveguide Junctions, Resonant Cavities, Transformer Circuits, and Receiving-Antennas/Illuminated-Scatterers\lbl{LTC}}
Although the main purpose of this paper is to present a systematic and straightforward  derivation that not only discloses the known frequency-domain and time-domain electromagnetic reciprocity theorems but also reveals new reciprocity and equivalent-current bilinear theorems in both the frequency and time domains, some of these theorems will be applied to the engineering examples of multiport waveguide junctions, resonant cavities, transformer circuits, and receiving antennas (or illuminated scatterers). 
\subsection{Multiport Waveguide Junctions\lbl{MWJ}}
\begin{figure}[h]
\centering
\includegraphics[height=2in,width=2.25in]{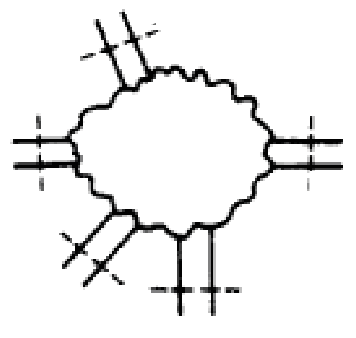}
\captionsetup{justification = centering}
\caption{Multiport PEC waveguide junction containing bianisotropic material.}
\label{Wavejunc}
\end{figure}

Begin with the multiport waveguide junction shown schematically in Fig. \ref{Wavejunc} where the inside walls of the wave\-guides and junction are perfectly electrically conducting (PEC).  At each reference plane (port) of each waveguide there is one (ingoing and/or outgoing) propagating waveguide mode at the frequency $\w$.
\subsubsection{Reciprocity Relations\lbl{RR}}\mbox{}\\[-4mm]
\par
Let there be reciprocal (possibly lossy) bianisotropic material inside the junction but no impressed currents inside the junction [see (\ref{Bian}) and (\ref{Bianr})].  Open all the waveguide ports with zero current except for two waveguides labeled  $a$ and $b$.  Application of the Lorentz reciprocity theorem in (\ref{3}) to two sets of fields at the waveguide reference planes $S_a$ and $S_b$ gives
\be{4arbwj}
\;\int\limits_{S_a}\![\vE_1\!\times\!\vH_2 - \vE_2\!\times\!\vH_1]\cdot\vnh\,dS  +\! \!\int\limits_{S_b}\![\vE_1\!\times\!\vH_2 - \vE_2\!\times\!\vH_1]\cdot\vnh\,dS \!= \!0.\,
\ee
\par
With the two sets of fields expressed in terms of real orthonormal modal basis functions in each waveguide (assumed filled with homogeneous isotropic material) and their voltages and currents as \cite[p. 255]{H&Y}
\be{omb}
\vE_{\overset{\scriptscriptstyle 1}{\scriptscriptstyle 2}}^a = V_{\overset{\scriptscriptstyle1}{\scriptscriptstyle2}}^a \ve_a,\;\;\vH_{\overset{\scriptscriptstyle 1}{\scriptscriptstyle 2}}^a = I_{\overset{\scriptscriptstyle1}{\scriptscriptstyle2}}^a \vh_a,\;\;\;\vE_{\overset{\scriptscriptstyle 1}{\scriptscriptstyle 2}}^b = V_{\overset{\scriptscriptstyle1}{\scriptscriptstyle2}}^b \ve_b,\;\;\vH_{\overset{\scriptscriptstyle 1}{\scriptscriptstyle 2}}^b = I_{\overset{\scriptscriptstyle1}{\scriptscriptstyle2}}^b \vh_b
\ee
(\ref{4arbwj}) reduces to
\be{omb'}
 V_1^a I_2^a -   V_2^a I_1^a      +         V_1^b I_2^b -  V_2^b I_1^b = 0.
\ee
Since the voltages and currents in the two waveguides are related by the linear impedance-matrix equations \cite[sec. 2.1c]{K&B}\footnote{The linear impedance-matrix equations are a consequence of the linear Maxwell equations with linear constitutive relations as well as the uniqueness of solution of these linear equations for the lossy multiport junction.  For lossless junctions, cavity resonances must be avoided to maintain finite voltages and currents with uniquely defined impedances \cite[ch. 5]{Dicke}.}
\be{scm}
V_{\overset{\scriptscriptstyle1}{\scriptscriptstyle2}}^a = Z_a I_{\overset{\scriptscriptstyle1}{\scriptscriptstyle2}}^a + Z_{ab} I_{\overset{\scriptscriptstyle1}{\scriptscriptstyle2}}^b,\;\; V_{\overset{\scriptscriptstyle1}{\scriptscriptstyle2}}^b = Z_b I_{\overset{\scriptscriptstyle1}{\scriptscriptstyle2}}^b + Z_{ba} I_{\overset{\scriptscriptstyle1}{\scriptscriptstyle2}}^a
\ee
(\ref{omb'}) becomes
\be{srr}
(Z_{ab} - Z_{ba})(I_1^b I_2^a - I_1^a I_2^b) =0
\ee
which implies (since the $I^a$ and $I^b$ can be chosen independently) the familiar two-port waveguide-junction reciprocity relation 
\be{frr}
Z_{ba} = Z_{ab}
\ee
or generalized to  a junction with $N$ number of ports and an $N\times N$ impedance matrix $\mathbb{Z}$ \cite[sec. 5.5]{Kerns}
\be{frrN}
\mathbb{Z} = \mathbb{Z}^\mft
\ee
where $\mathbb{V} = \mathbb{Z }\mathbb{I}$ with $\mathbb{V}$ and $\mathbb{I}$ the voltage and current column matrices.
\subsubsection{Lossless Relations\lbl{LR}}\mbox{}\\[-4mm]
\par
Let there be lossless bianisotropic material inside the junction satisfying (\ref{Bianrh}) (but not necessarily satisfying the reciprocity relations in (\ref{Bianr})) and no impressed currents inside the junction.  Open all the waveguide ports with zero current except for two waveguides labeled  $a$ and $b$.  Application of the conjugate reciprocity theorem in (\ref{3cc}) to two sets of fields at the waveguide reference planes $S_a$ and $S_b$ gives
\be{4arbwjL}
\;\int\limits_{S_a}\![\vE_1\!\times\!\vH^*_2 + \vE^*_2\!\times\!\vH_1]\cdot\vnh\,dS  +\! \!\int\limits_{S_b}\![\vE_1\!\times\!\vH^*_2 + \vE^*_2\!\times\!\vH_1]\cdot\vnh\,dS \!= \!0.\,
\ee
Proceeding in a fashion similar to that in Section \ref{RR}, we find the lossless impedance-matrix conditions for two of the ports as
\be{fll}
R_a =0,\;\;R_b=0,\;\;R_{ba} = -R_{ab},\;\;X_{ba} = X_{ab}
\ee
where $R$ and $X$ indicate resistance and reactance [$Z(\w)=R(\w)-iX(\w)$].  Notice that the resistance can be nonzero and even negative for the lossless off-diagonal impedance-matrix elements.
\par
For the $N\times N$ impedance matrix of the $N$-port junction, the lossless conditions can be expressed simply as \cite[secs. 5.4-5.5]{Kerns}
\be{fllN}
\mathbb{Z} = -\mathbb{Z}^{\mft *}.
\ee
\par
If the waveguide junction is both reciprocal and lossless, (\ref{frrN}) and (\ref{fllN}) reveal that
\be{frlN}
\mathbb{R} = 0,\;\; \mathbb{X} = \mathbb{X}^\mft
\ee
for both diagonal and off-diagonal resistances, where $\mathbb{Z}(\w)= \mathbb{R}(\w) - i\mathbb{X}(\w)$. 
\subsection{Degenerate Modes in Resonant Cavities\lbl{RC}}
In Section \ref{MWJ}, neither the reciprocity theorems in (\ref{3}) and (\ref{3cc}) nor the waveguide-junction impedance reciprocity relations and lossless conditions in (\ref{frrN}) and (\ref{fllN}), respectively, that these theorems were used to derive, are new.  In this section, the new reciprocity theorems in (\ref{3'}) and (\ref{3'cc}) are used to derive new orthogonality relations for the surface fields and currents of degenerate resonant modes in PEC cavities.
\subsubsection{Reciprocity Orthogonality\lbl{RO}}\mbox{}\\[-4mm]
\par
Consider a PEC cavity, for example, as shown in Fig. \ref{Wavejunc} with the waveguides closed off by perfect conductors.   Let there be bianisotropic material inside the cavity satisfying the lossless conditions in (\ref{Bianrh}) and the complementary reciprocity relations in (\ref{Bianra}) (as in free space) but with no impressed currents inside the cavity.  Then, because the tangential electric fields at the surface of the cavity are zero, the reciprocity theorem in (\ref{3'}) reduces to
\be{ROR}
\int\limits_S(\vH_1\times\vH_2)\cdot\vnh\,dS = 0
\ee
where $S$ is the inside PEC surface of the cavity.  Assume that the subscripted 1 and 2 fields refer to the $m$th and $n$th degenerate resonant-mode fields that can exist within the lossless cavity, so that (\ref{ROR}) can be rewritten as
\be{RORmn}
\int\limits_S(\vH_m\times\vH_n)\cdot\vnh\,dS = 0
\ee
for any two of these possible degenerate resonant modes. Since the tangential magnetic field at the PEC surface $S$ is related to the surface electric conduction current by $\vH_{\rm tan} = \vnh\times\vK$, this integral can also be expressed as
\be{RORmnJ}
\int\limits_S(\vK_m\times\vK_n)\cdot\vnh\,dS = 0.
\ee
The orthogonality integrals in (\ref{RORmn}) and (\ref{RORmnJ}) for the magnetic fields and currents at the surface of degenerate resonant modes in lossless PEC cavities containing bianisotropic material satisfying the complementary reciprocity relations in (\ref{Bianra}) have evidently not been derived previously.  These surface orthogonalities hold for the special case of degenerate resonant modes in empty (free space) PEC cavities.
\subsubsection{Conjugate Reciprocity Orthogonality\lbl{CRO}}\mbox{}\\[-4mm]
\par
The conjugate reciprocity theorem in (\ref{3'cc}) can also be applied to the degenerate resonant modes of a PEC cavity filled with bianisotropic material obeying the lossless conditions in (\ref{Bianrh}) and the complementary conjugate reciprocity relations in (\ref{Bianrah}) to yield conjugate equations corresponding to (\ref{RORmn}) and (\ref{RORmnJ}), namely
\be{RORmnC}
\int\limits_S(\vH_m\times\vH^*_n)\cdot\vnh\,dS = 0
\ee
and
\be{RORmnJC}
\int\limits_S(\vK_m\times\vK^*_n)\cdot\vnh\,dS = 0.
\ee
\par
These PEC cavity degenerate resonant-mode orthogonalities in (\ref{RORmn})-(\ref{RORmnJ}) and (\ref{RORmnC})-(\ref{RORmnJC}) can immediately be seen to hold for free-space PEC spherical cavities because the dot products of the spherical vector wave functions $\bm{M}$ and $\bm{N}$ of the spherical cavity resonances obey these same orthogonality integrals with $\bm{M}$ and $\bm{N}$ related by $\bm{N} = \vnh\times \bm{M}$ and $\bm{M} = \bm{N}\times\vnh$ \cite{Y&W}.
\subsection{Transformer Circuits\lbl{TC}}
\begin{figure}[h]
\includegraphics[height=1.25in,width=3.5in]{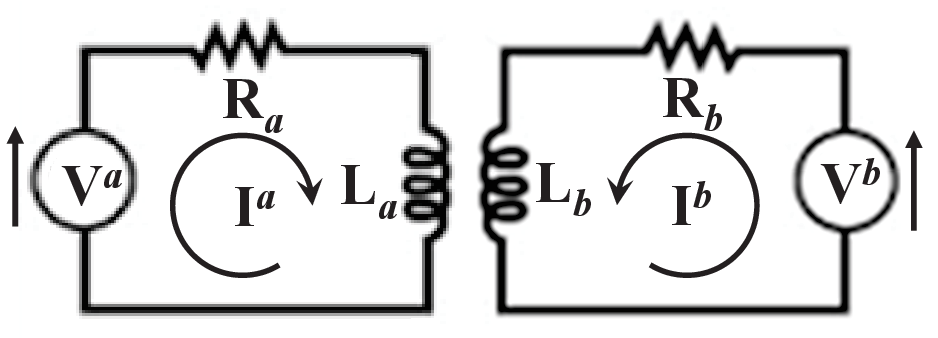}
\caption{Lossy transformer circuit.}
\label{Transformer}
\end{figure}

The Lorentz reciprocity theorem can be applied to the fields and voltage sources of the linear lossy transformer circuit shown in Fig. \ref{Transformer}.  Ignoring possible hysteresis, a transformer contains linear anisotropic magnetic material; however, in the present derivation, bianisotropic material is allowed.   
\par
The reciprocity between the impedances of the transformer can be derived by changing the voltage sources shown in Fig. \ref{Transformer} to shielded power supplies feeding the transformer circuit through single-propagating-mode waveguides and applying (\ref{3}) to the surfaces enclosing the power supplies and their waveguide-mode reference planes, as well as the surface at an infinite radius.
\par
However, a more direct way to proceed, that maintains the simple voltage sources shown in Fig. \ref{Transformer}, is to apply the Lorentz reciprocity theorem in (\ref{3}) to the infinite volume outside the surfaces enclosing the impressed voltage sources in $V^a$ and $V^b$, assuming reciprocal bianisotropic transformer material.  The surfaces $S^a$ and $S^b$ cut through the two wire leads connected to $V^a$ and $V^b$.  Then, because the surface integral at infinity is zero 
\be{4tr}
\int\limits_{S^a+S^b}(\vE_1\times\vH_2 - \vE_2\times\vH_1)\cdot\vnh\,dS = 0.
\ee
Under the assumption of quasi-electrostatic and quasi-magnetostatic fields, such that
\begin{subequations}
\label{qs}
\be{qsa}
\vE = -\nabla \phi
\ee
\be{qsb}
\nabla\times\vH = \vJ
\ee
\end{subequations}
near $S^a$ and $S^b$, where $\phi$ is the potential (voltage) function, the integrals in (\ref{4tr}) can be shown to reduce to
\be{4trVI}
V_1^aI_2^a -V_2^aI_1^a +V_1^bI_2^b -V_2^bI_1^b =0.
\ee
With the transformer impedance relations
\begin{subequations}
\label{trimp}
\be{trimpa}
V^a =(R_a-i\w L_a)I^a -i\w M_{ab}I^b
\ee
\be{trimpb}
V^b =(R_b-i\w L_b)I^b -i\w M_{ba}I^a
\ee
\end{subequations}
inserted into (\ref{4trVI}), one obtains
\begin{subequations}
\label{4bTab}
\be{4bTabV}
I_1^a i\w M_{ab}I_2^b  + I^b_1 i\w M_{ba}I_2^a =  I_2^a i\w M_{ab}I_1^b + I^b_2 i\w M_{ba}I_1^a
\ee
or
\be{4bTabV'}
I_1^a I_2^b (M_{ab}-M_{ba})   =  I_2^a I_1^b (M_{ab}-M_{ba})
\ee
\end{subequations}
where $(-i\w M_{ab}, -i\w M_{ba})$ are the mutual transformer impedances for circuits $a$ and $b$, respectively.  The terms containing the resistances and self-inductances cancel.   Since the currents in circuits $a$ and $b$ can be chosen independently,  (\ref{4bTabV'}) shows that
\be{4bTS}
i\w M_{ba} = i\w M_{ab}
\ee
the reciprocity relation between the mutual impedances of the transformer.
\par
The equality of the reactances in (\ref{4bTS}) conforms to the usual assumption for transformers that the mutual impedance of a transformer can be expressed as $\pm i\w M$ with $M$ a real number.   However,   there can be a phase change in the mutual coupling between the two halves of the transformer circuit if the coils are separated by a large enough distance.   That is, $M$ should come out to be a complex rather than a real number if the derivation is rigorous for arbitrarily large separations of the two halves of the transformer circuit even though the circuit of each transformer coil remains quasistatic in dimensions.
\par
In other words, if the two coils of the transformer are separated beyond fractional-wavelength (quasistatic) distances, $-i\w M_{ab} = -i\w M_{ba}$ in (\ref{4bTS}) can have real parts $R_{ab}=R_{ba}$ where this resistance can be positive or negative depending on the separation distance of the two coils.  Of course, conservation of energy requires that these mutual resistances have to be small enough that they do not overcome the losses in $R_a$ and $R_b$ which have to include the radiation resistances of the two coil circuits (antennas) needed to have coupling of the two coils beyond quasistatic coupling.
\subsection{Output of a Receiving Antenna in Terms of the Incident Field over the Antenna\lbl{RA}}
Lastly, a noteworthy formula is derived for the output of a linear receiving antenna in terms of the incident field (in the absence of the antenna) over the impressed and induced sources of the antenna in its transmit mode.  The proof of the theorem is facilitated by combining the Lorentz-like equivalent-current bilinear theorem in (\ref{4PMb}) with the Lorentz reciprocity theorem in (\ref{3}).
\begin{figure}[h]
\hspace{2mm}
\includegraphics[height=1.35in,width=3.15in]{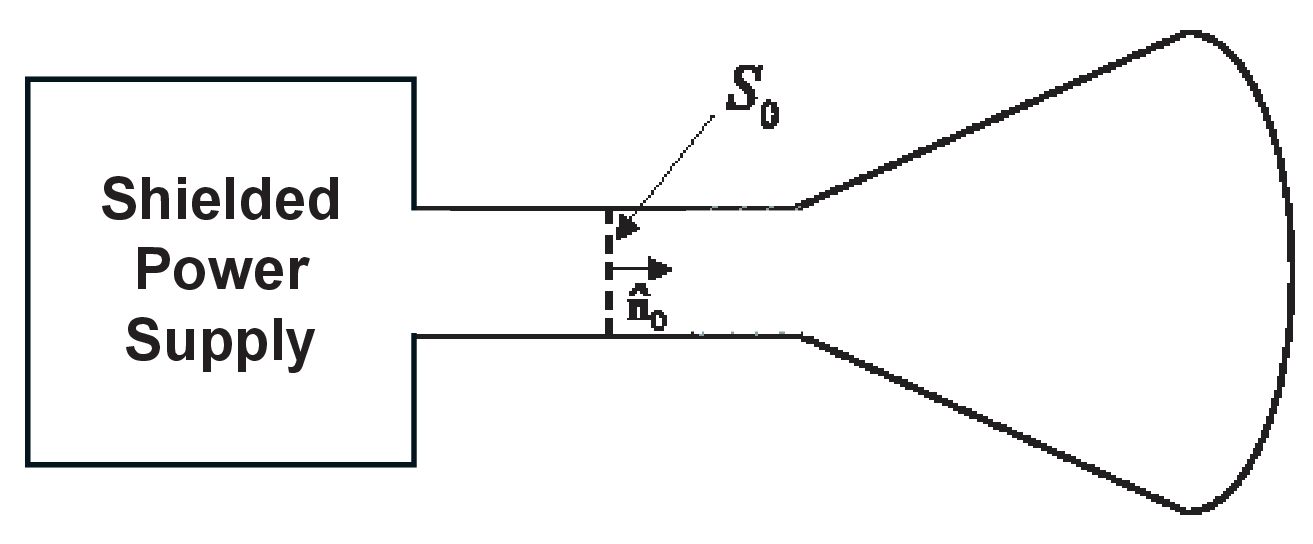}
\caption{General antenna with single-propagating-mode feed waveguide and shielded power supply separated from the antenna proper by the reference plane $S_0$ (waveguide port).   The antenna can be composed of bianisotropic material, which includes any perfect conductors such as the walls of the shielded power supply where $\vE=0$.  There can also be bianisotropic material inside the shielded power supply.}
\label{Antenna}
\end{figure}
\par
Consider the antenna shown in Fig. \ref{Antenna} excited in the transmit mode by an impressed current $\vtJ_2 = \vtJ_p $ located in the shielded power supply.  Remove the antenna and impress a current $\vtJ_1=\vtJ^{\rm inc}$ in free space, where the superscript ``inc'' denotes the incident sources and fields in the absence of the antenna.   Apply the Lorentz-like equivalent-current bilinear theorem in (\ref{4PMb}) to these two sets of impressed currents and their induced fields throughout all space ($\V_\infty$) to get
\be{Ant1}
\int\limits_{\V_\infty}\vE\cdot\vtJ^{\rm inc}d\V =\int\limits_{\V_\infty} \vE^{\rm inc}\!\!\cdot\vJ_p d\V
\ee
where $\vE$ is the total electric field produced by the sources $\vJ_p$ given as
\be{Ant1'}
\vJ_p = \vJ_{eq2} = \vtJ_p +  \vJ^{\rm ind}_2 - i\w \vP^{\rm ind}_2 + \nabla\times\vM^{\rm ind}_2
\ee
with the superscript ``ind'' denoting induced sources.
\par
Next consider the antenna in Fig. \ref{Antenna} and the volume $\V_0$ outside the power supply.  Let the $\vtJ_1=\vtJ^{\rm inc}$ and $\vtJ_2=\vtJ_p$ impressed currents be the same as defined above, but now with the $\vtJ^{\rm inc}$ current applied in the presence of the antenna (assuming $\vtJ^{\rm inc}$ is outside the power supply) so that there are now induced sources $\vJ_{eq1}^{\rm ind}$ in the receiving antenna.   Apply the Lorentz reciprocity theorem for reciprocal bianisotropic (or adjoint-antenna) fields in (\ref{3}) to the volume $\V_0$ outside the power supply for these two sets of sources to get (using the waveguide fields given in (\ref{omb}))
\be{Ant2}
VI_{\rm rec} - V_{\rm rec}I = \int\limits_{\V_0}\vE\cdot\vtJ^{\rm inc}d\V
\ee
where $V_{\rm rec}$ and $I_{\rm rec}$ are the received voltage and current of the antenna placed in the incident field.  The transmitted voltage and current are denoted by $V$ and $I$.
Since $\vtJ^{\rm inc} = 0$ in the shielded power supply, $\V_\infty$ can be changed to $\V_0$ in the first integral of (\ref{Ant1}); then (\ref{Ant2}) and (\ref{Ant1}) yield
\be{Ant3}
VI_{\rm rec} - V_{\rm rec}I = \int\limits_{\V_a} \vE^{\rm inc}\!\!\cdot\vJ_p d\V
\ee
where $\V_a$ is the volume of all the induced sources   (including the currents in the walls of the shielded power supply) of the antenna in the transmit mode  as well as the volume inside the power supply so that $\V_a$ includes $\vtJ_2=\vtJ_p$ and any induced sources inside the power supply.
\par
If $Z_{\rm a}$ is the input impedance of the antenna ($V=Z_{\rm a} I$) and $Z_p$ the input impedance of the power supply ($V_{\rm rec} = - Z_p I_{\rm rec}$),  (\ref{Ant3}) simplifies to
\be{Ant4}
V_{\rm rec}(Z_{\rm a}/Z_p+1)  = -\frac{1}{I}\int\limits_{\V_a} \vE^{\rm inc}\!\!\cdot\vJ_p d\V
\ee
where, to reiterate, $V_{\rm rec}$ is the received voltage from the $\vE^{\rm inc}$ field incident upon the antenna in the receive mode, and $\vJ_p$ is the total (impressed plus induced) transmitting sources with the transmitting impressed current $\vtJ_p$ in the power supply of the antenna in the transmit mode.  If $Z_p = \infty$ so that $V_{\rm rec} = V_{\rm oc}$, the open-circuit received voltage ($I_{\rm rec}=0$), (\ref{Ant4}) becomes for a unit transmitting current ($\vtJ_p$ chosen so that $I=1$)
\be{Ant5}
V_{\rm oc} = -\int\limits_{\V_a} \vE^{\rm inc}\!\!\cdot\vJ_p d\V
\ee
a result obtained by Kerns for adjoint bianisotropic antennas without a detailed proof \cite{KernsVoc}, and by Weeks for scalar permittivity/conductivity and permeability antennas with point sources in the presence of a pair of antenna terminals without a shielded power supply \cite[p. 296]{Weeks}.  Collin \cite{Collin2} obtains similar results for scalar permittivity and permeability with electric and magnetic currents.
\subsubsection{Scattered Field in Terms of the Incident Field over the Scatterer\lbl{Scat}}\mbox{}\\[-4mm]
\par
The scattered electric field at a point $\vr'$ from a reciprocal bianisotropic scatterer can be similarly expressed in terms of the integral over the scatterer of the incident electric field (in the absence of the scatterer) multiplied by the equivalent current induced in the scatterer by a radiating electric dipole located at $\vr'$.  Proceeding exactly as with the antenna in Fig. \ref{Antenna} but with the antenna proper replaced by a scatterer and the power supply replaced by just an impressed current $\vtJ_2 $, one finds from the Lorentz-like equivalent-current bilinear theorem in (\ref{4PMb}) integrated over all space (and the scatterer removed for the first impressed current $\vtJ^{\rm inc}$)
\be{Sca1}
\int\limits_{\V_\infty}\vE_2\cdot\vtJ^{\rm inc}d\V =\int\limits_{\V_\infty} \vE^{\rm inc}\cdot\vJ_p d\V
\ee
with
\be{Sca1'}
\vJ_p = \vJ_{eq2} = \vtJ_2 +  \vJ^{\rm ind}_2 - i\w \vP^{\rm ind}_2 + \nabla\times\vM^{\rm ind}_2 = \vtJ_2 + \vJ^{\rm ind}
\ee
the sum of the impressed current $\vtJ_2$ and the sources it induces in the scatterer.
\par
Next apply the Lorentz reciprocity theorem in (\ref{4b}) over all space for reciprocal (or adjoint) bianisotropic scatterers  to get (with $\vtM=0$ and the scatterer present for both impressed currents)
\be{4Sca}
\int\limits_{\V_\infty}\vE_2\cdot\vtJ^{\rm inc}d\V =\int\limits_{\V_\infty} \vE\cdot\vtJ_2 d\V
\ee
with $\vE = \vE^{\rm sc} + \vE^{\rm inc}$, the sum of the incident and scattered fields from $\vtJ^{\rm inc}$.  Subtraction of (\ref{4Sca}) from (\ref{Sca1}) yields
\be{Sca2}
\int\limits_{\V_\infty}\vE^{\rm sc}\!\!\cdot\vtJ_2d\V =\int\limits_{\V_{\rm sc}} \vE^{\rm inc}\!\!\cdot\vJ^{\rm ind} d\V
\ee
with $\V_{\rm sc}$ the volume of the scatterer.  Choosing $\vtJ_2$ as a point current density $\vtJ_2 = -i\w p_0\vxh\delta(\vr-\vr')$ (and $\vr'$ outside the scatterer so as to avoid possible singularities in the induced equivalent current) converts (\ref{Sca2}) to 
\be{Sca3}
E_x^{\rm sc}(\vr') = \frac{-1}{i\w p_0}\int\limits_{\V_{\rm sc}}\vJ_{\bm{x}}^{\rm ind}(\vr',\vr)\cdot \vE^{\rm inc}(\vr) d\V
\ee
where the constant $p_0$ has the dimensions of an electric dipole moment.
Vectorially adding the analogous equations with $\vyh$ and $\vzh$, and switching the vectors $\vr$ and $\vr'$, result in the compact dyadic expression
\be{Sca4}
\vE^{\rm sc}(\vr) = \frac{-1}{i\w p_0} \int\limits_{\V_{\rm sc}}\dJ^{\rm ind}\!(\vr,\vr')\cdot \vE^{\rm inc}(\vr') d\V'
\ee
which gives the scattered field at any point in space $\vr$ outside the scatterer in terms of the incident field $\vE^{\rm inc}(\vr')$ (in the absence of the scatterer) over the scatterer volume $\V_{\rm sc}$ dotted into the dyadic equivalent current $\dJ^{\rm ind}\!(\vr,\vr')$ induced in the reciprocal scatterer by a dyadic electric-dipole-moment current density $-i\w p_0\dI\delta(\vr'-\vr)$ located at the external point $\vr$.   The $\dJ^{\rm ind}\!(\vr,\vr')$ acts as an electric dyadic Green's function for the incident field over the scatterer.
\section{Conclusion}
Motivated by reciprocity theorems (along with Poynting's theorem) being the most widely used bilinear relationships in electromagnetics, a systematic derivation from Maxwell's equations for dipolar media applied to radiators and scatterers discloses all the known reciprocity theorems (in their most general forms) and reveals new reciprocity theorems in the frequency and time domains.  The general bianisotropic reciprocity relations sufficient for the validity of the conventional and conjugate reciprocity theorems also emerge naturally from the systematic straightforward analysis.  In addition,  useful equivalent-current bilinear  theorems are derived in the frequency and time domains that don't require any reciprocity relations and are applicable to time-varying media.   Some of the conventional and conjugate frequency-domain reciprocity theorems, as well as the equivalent-current bilinear  theorems, are applied to waveguide junctions, cavity resonators,  transformer circuits, and receiving antennas (or illuminated scatterers) with attention given to the required underlying assumptions.
\section*{Acknowledgments}
The manuscript benefited from discussions with (in alphabetical order) A. Al\`u, O. Breinbjerg, C. Caloz, and M.G. Silveirinha.

\end{document}